\documentclass[11pt,leqno]{article}
\usepackage{amsthm,amsfonts,amssymb,amsmath,oldgerm,mathtools}
\usepackage{fullpage,graphicx,float,mathrsfs,xcolor}

\numberwithin{equation}{section}

\newcommand{\RM}{{\mathbb{R}}}
\newcommand{\CM}{{\mathbb{C}}}
\newcommand{\NM}{{\mathbb{N}}}
\newcommand{\ZM}{{\mathbb{Z}}}
\newtheorem{theorem}{Theorem}[section]
\newtheorem{proposition}[theorem]{Proposition}

\newtheorem{lemma}[theorem]{Lemma}
\newtheorem{remark}[theorem]{Remark}
\theoremstyle{definition}

\allowdisplaybreaks[3]
\begin{document}

\title{Bifurcation \& Stability of Wave Trains in Dispersion Generalized Ostrovsky Equations}
\author{
  John D.~Carter\\
  Mathematics Department\\
  Seattle University\\
  \texttt{carterj1@seattleu.edu}
  \and
  Mathew A. Johnson\\
  Department of Mathematics\\
  University of Kansas\\
  \texttt{matjohn@ku.edu}
}
\maketitle

\begin{abstract}
We consider the influence of fluid rotation on the existence and stability of periodic traveling surface water waves by examining, both analytically and numerically, periodic traveling-wave solutions in the dispersion-generalized Ostrovsky equation.  The existence and stability of asymptotically small-amplitude periodic traveling-wave solutions has been studied previously by other authors.  In this paper, we show show that these local solution branches can be continued globally, and we use a Fourier-Floquet-Hill method to numerically study the stability spectra of waves along the global bifurcation branches.
\end{abstract}

\section{Introduction}
\label{Introduction}

The Euler equations are known to describe the flow of an incompressible, irrotational, inviscid fluid over a horizontal, impenetrable bed~\cite{LannesBook}.  Given their highly nonlinear and nonlocal structure, researchers have long sought more tractable models that well approximate the dynamics of the free surface, at least in particular asymptotic regimes.  One of the most famous asymptotic models is the Korteweg-de Vries (KdV) equation, which can be written in nondimensional form as
\begin{equation}\label{KdV}
%u_t-u_{xxx}+\left(u^2\right)_x=0.
u_t+u_x+\frac{1}{6}u_{xxx}+\left(u^2\right)_x=0.
\end{equation}
Here $t$ is the temporal variable, $x$ is the spatial variable in the predominant direction of wave propagation, and $u=u(x,t)$ is a real-valued function describing the surface displacement from the undisturbed  fluid depth.  The KdV equation well approximates the water wave problem in a small-amplitude and long-wavelength regime.  See, for example, \cite[Section 7.4.5]{LannesBook} and \cite{SW00,SW02}.

While the KdV equation accurately predicts both solitary and periodic traveling-wave solutions that are present in the full water-wave problem, there are important nonlinear water-wave phenomena that the KdV equation is incapable of describing, such as wave breaking, wave peaking into sharp crests, and Benjamin-Feir (modulational) instabilities.  This should not be surprising  since the linear phase velocity for the KdV equation about a wave with wave number $k$, given by
\begin{equation}
c_{KdV}(k)=1-\frac{k^2}{6},
\end{equation}
is generally a poor approximation for that of the water wave problem.  The linear phase velocity for such unidirectional (right-moving) waves in the water-wave problem is given by
%\footnote{Here, we are restricting to the right-moving waves.}
\begin{equation}
c_{WW}(k)=\sqrt{\frac{\tanh(k)}{k}}.
\end{equation}
For small $k$ this can be expanded as
\begin{equation}
c_{WW}(k)=1-\frac{k^2}{6}+\mathcal{O}(k^4)=c_{KdV}(k)+\mathcal{O}(k^4).
\end{equation}
Therefore, the KdV equation can be regarded as approximating up to second order the dispersion relation of the unidirectional water wave problem in the long-wavelength limit.  As such, the KdV equation clearly loses relevance for short and even intermediately long waves,  and hence it cannot explain higher frequency phenomena such as wave breaking, wave peaking into sharp crests, and Benjamin-Feir instabilities.

To address this short coming of the KdV equation, Whitham \cite{Whithambook} proposed the pseudo-differential model
\begin{equation}\label{e:Whitham_WW}
u_t+\mathcal{M}_{W}u_x+\left(u^2\right)_x=0
\end{equation}
where $\mathcal{M}_{W}$ is a Fourier multiplier with Fourier multiplier matching $c_{WW}$, i.e.
\begin{equation}
\widehat{\mathcal{M}_Wf}(k)=c_{WW}(k)\widehat{f}(k),
\end{equation}
where the ``hat" denotes the standard Fourier transform.  Whitham posited that  \eqref{e:Whitham_WW} may offer an improvement over the KdV equation for describing water-wave phenomena outside of the long-wavelength regime since it  combines the full unidirectional dispersion relation of water waves with a canonical shallow-water nonlinearity.  In recent years, it has been shown over and over that Whitham was indeed correct, as equation \eqref{e:Whitham_WW}, now commonly referred to as the Whitham equation, is known to describe wave breaking and peaking, qualitatively describes the famous Benjamin-Feir instability of short water waves, and accurately predicts the evolution of certain laboratory water waves: see, for example, \cite{EK,Sanford2014,HurJohnson2015,Moldabayev,WhithamComp,Whithamcusp,WhithamNearExtreme}.

Given the success of the Whitham equation in describing shallow-water-wave phenomena outside of the long-wave regime, various authors have built upon this idea by incorporating additional physical effects into the linear phase speed including, for example, surface tension and constant vorticity, see \cite{Hur2015,Dinvay,Kharif2018,STWhitham,Binswanger,CVWhitham,vorW}.  This leads to the consideration of dispersion-generalized Whitham equations of the form
\begin{equation}\label{e:Whitham}
u_t+\mathcal{M}u_x+\left(u^2\right)_x=0,
\end{equation}
where $\mathcal{M}$ is a (relatively) general Fourier multiplier with symbol $m(k)$ which need only satisfy a few non-degeneracy, smoothness, and growth conditions.  Several well-known models can be recovered from \eqref{e:Whitham} by choosing $m(k)$ appropriately.  For example, $m(k)=1-\frac{1}{6}k^2$ is the KdV equation, $m(k)=-|k|$ is the Benjamin-Ono (BO) equation, $m(k)=k\coth(k)$ is the Intermediate Long Wave (ILW) equation, and $m(k)=\sqrt{\tanh(k)/k}$ is the Whitham equation.  Full-dispersion models that allow for bidirectional wave propagation have also been considered.  See, for example, \cite{WhithamComp,CJ18,EJC19,HP}.

Continuing along these lines, there has recently been a string of works studying the additional physical effect of background fluid rotation on the dynamics of periodic wave trains.  See, for example, \cite{OstrovskyMI,OstrovskyHF,JOP26,WJ17}. A now classical and well-studied model for the unidirectional propagation of weakly nonlinear surface and internal waves in a rotating fluid in the long-wavelength and small-amplitude regime is the Ostrovsky~\cite{Lev78} equation,
\begin{equation}\label{e:ost}
\left(u_t+\beta u_{xxx}+\left(u^2\right)_x\right)_x=\gamma u.
\end{equation}
Here $\beta\neq 0$ is a dispersion coefficient and $\gamma$ is the Coriolis parameter quantifying the rotational effect of the fluid.  The linear dispersion relation for \eqref{e:ost} is given by
\begin{equation}
\omega(k) = \frac{\gamma}{k}-\beta k^3.
\label{OstrovskyDR}
\end{equation}
This shows that the Coriolis dispersion significantly effects the dispersion of long waves, thus introducing a ``large-scale" dispersion into the modeling that is not present in the KdV equation.  Equations (\ref{OstrovskyDR}) and (\ref{e:ost}) establish that periodic solutions to the Ostrovsky equation must have zero mean in order to avoid secular growth or decay.  Since its introduction, the Ostrovsky equation has found relevance in several other fields.  Interested readers can consult \cite{Ben92,OS98,Step20} and the references therein.

In the spirit of Whitham's work, one can naturally study the incorporation of additional physical effects into the Ostrovsky equation by introducing the dispersion-generalized Ostrovsky (dgO) equation
\begin{equation}    \label{OEqn}
    \left(u_t+\beta\mathcal{M}u_{x}+\left(u^2\right)_x\right)_x=\gamma u,
\end{equation}
where, as above, $\beta\neq 0$ and $\gamma$ are real constants.  Just as with the classical Ostrovsky equation \eqref{e:ost}, the dgO equation only admits periodic solutions that have zero mean.  Additionally, we note that \eqref{OEqn}, posed on an appropriate set of $L$-periodic functions with mean-zero, 
is an infinite dimensional Hamiltonian system with Hamiltonian
structure
\begin{equation}
    u_t=-\partial_x\frac{\delta \mathcal{H}}{\delta u}(u)
\end{equation}  
where $\mathcal{H}$ is the Hamiltonian functional
    \begin{equation}
        \mathcal{H}(u)=\frac{1}{2}\int_{-L/2}^{L/2}\left(\beta u\mathcal{M}u+\frac{2}{3}u^3+\gamma\left(\partial_x^{-1}u\right)^2\right)~dx.
        \label{Hamiltonian}
    \end{equation}
Using that $\partial_x$ is skew adjoint with respect to the standard $L^2_{\rm per}(0,L)$ inner-product, it is clear that $\mathcal{H}(u)$ is a conserved
quantity for the flow induced by \eqref{OEqn}.  Additionally, we note that (square of the) $L^2$-norm
    \begin{equation}
        \mathcal{P}(u)=\int_{-L/2}^{L/2}u^2~dx,
        \label{L2norm}
    \end{equation}
often referred to as the momentum, is also a conserved quantity\footnote{We note that the conservation of $\mathcal{P}$ is associated with the fact that the dgO equation is invariant with respect to spatial translations.} for the flow induced by \eqref{OEqn}.  Below, we will report on the dependence of these conserved quantities on the wave height of solutions of a fixed period.

\begin{remark}\label{R:monotone}
We note in several previous works  that the monotonicity of the conserved quantities as functions of the wave height is intimately connected to the stability of the underlying wave.  For example, the stability of solitary wave solutions of the classical KdV equation \eqref{KdV} follows from the monotonicity of the $L^2$-norm, evaluated along the global bifurcation branch of solitary waves, with respect to the wave speed (which serves essentially as a proxy for wave height).  Similarly, in the case of periodic solutions the $L^2$-norm and the Hamiltonian of $L$-periodic traveling-wave solutions of the KdV equation are known to be strictly increasing functions of the wave height.  On the other hand, for $L$-periodic traveling-wave solutions of the Whitham equation \eqref{e:Whitham_WW} and of the Euler equations it is known that both the $L^2$-norm and the associated Hamiltonians oscillate as functions of the wave height: see~\cite{LongFox77,LongFox78,WhithamNearExtreme}.  For the Whitham and Euler equations, along solution branches with fixed period, the waves become unstable to co-periodic perturbations precisely when the first extremum of the Hamiltonian is achieved, see~\cite{CFKK23,Tanaka,WhithamNearExtreme}.  It thus seems natural to expect that turning points of the Hamiltonian as a function of wave height may be indicative of a transition to a co-periodic spectral instability. In our work, we see that by incorporating fluid rotation (hence considering the dgO equation \eqref{OEqn} instead of the dispersion generalized Whitham equation \eqref{e:Whitham}) the monotonicity of the Hamiltonian depends sensitively on the period of the underlying solution branch, and additionally turning points of the Hamiltonian do not appear to indicate a transition to co-periodic instability.  See Section \ref{SectionResults} for details.
\end{remark}

%
%The dGO admits the following conserved quantities
%\begin{subequations}
%    \begin{equation}
%        \mathcal{Q}_1=\int_{-L/2}^{L/2}u~dx,
%        \label{Mean}
%    \end{equation}
%    \begin{equation}
%        \mathcal{Q}_2=\int_{-L/2}^{L/2}u^2~dx,
%        \label{L2norm}
%    \end{equation}
%    \begin{equation}
%        \mathcal{Q}_3=\frac{1}{2}\int_{-L/2}^{L/2}\left(\beta u\mathcal{M}u+\frac{2}{3}u^3+\gamma\left(\partial_x^{-1}u\right)^2\right)~dx,
%        \label{Hamiltonian}
%    \end{equation}
%\end{subequations}
%where $L$ is the spatial period of the solution.  The quantity $\mathcal{Q}_1$ must equal zero for all $t$ in order to avoid secular growth when $\gamma\ne0$.  The quantity $\mathcal{Q}_2$ is known as the $L^2$-norm.  The quantity $\mathcal{Q}_3$ is the Hamiltonian for the dgO equation.  The Hamiltonian structure is given by
%\begin{equation}
%    u_t=-\partial_x\frac{\delta \mathcal{Q}_3}{\delta u}.
%\end{equation}   

The existence and stability of asymptotically small-amplitude traveling-wave solutions to \eqref{OEqn} for a wide class of Fourier multipliers $\mathcal{M}$ were studied in \cite{OstrovskyMI}.  There, the authors further reported results for specific model equations including the classical Ostrovsky equation, a fractional Ostrovsky equation, the Whitham-Ostrovsky equation, and the ILW-Ostrovsky equation.  They additionally studied the effects of adding surface tension on the modulational instability of periodic traveling-waves.  The authors found that the presence of the rotational term $\gamma u$ in \eqref{OEqn} had a dramatic effect on the modulational instability of periodic traveling-waves.  For example, while all periodic traveling-wave solutions of the classical KdV equation are known to be modulationally stable \cite{BD,BrJ10,BrJK11}, periodic traveling-wave solutions for its rotational counterpart (i.e. the classical Ostrovsky equation) are unstable with respect to the modulational instability provided their wavelength is sufficiently small \cite[Corollary 1.6]{OstrovskyMI}.

In this work, our goal is to analytically and numerically investigate the existence and stability of periodic traveling-wave solutions of both small and large amplitude in particular dispersion-generalized Ostrovsky models.  In this way, we are extending the asymptotic small-wave analysis in \cite{OstrovskyMI} to large-amplitude wave trains, thereby offering new conjectures for large-amplitude waves in hopes of spurring further analytical study.  To this end, we generate our large-amplitude waves by numerically continuing the local bifurcation branches that were constructed analytically in \cite{OstrovskyMI}, and we investigate the stability of waves along the global bifurcation branch by using the Floquet-Hill method \cite{DK} to numerically determine the stability spectra.

The results of our numerical experiments can be compared to two important but natural benchmarks.  First, our numerical results on large-amplitude waves can be compared to the analytical results in \cite{OstrovskyMI} for asymptotically small Stokes waves.  Secondly, our numerical results for the dgO equation can be compared to analogous results (analytical or numerical, as available in the literature) for their non-rotational counterparts, thus providing insight into the role of fluid rotation on the existence and stability of large-amplitude wave trains.  Note that even for small-amplitude periodic traveling-waves, it is shown analytically in \cite{OstrovskyMI} that while such solutions of the KdV equation are spectrally stable, such solutions in the classical Ostrovsky equation are unstable when their frequency is sufficiently large.  Our numerical results suggest that this destabilizing effect of fluid rotation continues to persist (even more so!) for large-amplitude waves.  Additionally, while the three model equations considered here (classical Ostrovsky, ILW-Ostrovsky, and Whitham-Ostrovsky) seemingly admit multi-phase waves, their non-rotational counterparts (the KdV, ILW, and Whitham equations, respectively) do not.  Finally, our work provides interesting and new 
observations pertaining to the existence of highest cusped waves and their regularity in the Whitham-Ostrovsky equation,
including how the regularity of the limiting highest wave may depend sensitively on $\beta$, $\gamma$, and the period 
of the limiting wave.  
As such, our work identifies interesting ways in which Ostrovsky-type fluid rotation effects the existence and stability of periodic traveling-waves, and we hope that this work spurs future investigations into these directions.

\begin{remark}
We emphasize that throughout our work that we will only consider the $\beta\neq 0$ case.  Taking $\beta=0$ in \eqref{OEqn} corresponds to neglecting the linear dispersion term, thereby reducing it to
\begin{equation}
\left(u_t+(u^2)_x\right)_x=\gamma u,
\end{equation}
which is often referred to as the reduced Ostrovsky equation or, sometimes, as the Hunter-Saxton model~\cite{HS1991}.  The reduced model above has several mathematical advantages as it is completely integrable via the inverse scattering transform and hence also possessing an infinite number of conserved quantities.  While there has been a significant amount of  work done concerning the stability of periodic traveling-wave solutions to the reduced Ostrovsky equation (see, for example, \cite{GP17,JP16} and references therein), there is considerably less work concerning the stability of such waves outside of this integrable case (and even less so in the dispersion generalized model \eqref{OEqn}.  See, for example, \cite{OstrovskyMI,JOP26}).
\end{remark}

The organization of the remainder of this paper is as follows.  In Section \ref{BifContComp}, we discuss the local and global bifurcation of periodic traveling-wave solutions to the dispersion generalized Ostrovsky equation \eqref{OEqn}.  We further provide conjectures regarding the existence of highest (cusped) waves at the end of the global bifurcation branch (in the case when $\mathcal{M}$ is a smoothing operator), and end the section with a discussion on the numerical approximation of periodic traveling-wave solutions of \eqref{OEqn}.  In Section \ref{SectionStab}, we discuss the stability of periodic traveling-wave solutions to \eqref{OEqn} from both analytical and computational perspectives.  Finally, in Section \ref{SectionResults}, we present our numerical results regarding the existence and spectral stability of periodic traveling-wave solutions to the classical Ostrovsky, ILW-Ostrovsky, and Whitham-Ostrovsky equations.

\section{Periodic traveling-waves: Bifurcation, Continuation, \& Computation}
\label{BifContComp}

We begin by considering periodic traveling-wave solutions of the dispersion-generalized Ostrovsky equation.  Such solutions have the form
\begin{equation}
    u(x,t)=f(x-ct)=f(\xi),
    \label{TWAnsatz}
\end{equation}
where $c$ is a real constant and $f$ is a smooth, real-valued function of $\xi:=x-ct$ with period $L>0$.  Substituting this ansatz into \eqref{OEqn} implies that the profile $f$ must satisfy
\begin{equation}\label{TWEqn}
-cf^{\prime\prime}+\beta\mathcal{M}f^{\prime\prime}+\left(f^2\right)^{\prime\prime}=\gamma f,
\end{equation}
where ``prime'' denotes differentiation with respect to the traveling coordinate $\xi$.  Since \eqref{TWEqn} is generically a nonlocal equation, the existence theory for its periodic solutions is delicate.  In fact, even in the case of the classical Ostrovsky equation, as far as we are aware, the existence of closed-form solutions in terms of elementary functions is unknown, and the existence itself cannot be determined easily from phase plane analysis because the phase space is four-dimensional.    Note that direct integration shows that all periodic or localized (i.e.~solitary-wave) solutions of \eqref{TWEqn}  necessarily have zero mean over a period.

Consequently, many authors construct periodic and solitary waves through bifurcation theory or variational techniques.  For the case of the classical Ostrovsky equation, the reader may consult \cite{OstrovskyMI,BP23,HSS17,IM08,JP16,LL06,LL07,LLW12,PS20}.  In particular, we note that in \cite{OstrovskyMI} the authors use a Lyapunov-Schmidt reduction to study the local bifurcation of $2\pi/\kappa$-periodic solutions of \eqref{TWEqn} bifurcating from the trivial state $f=0$, and we begin below by recalling these results.  We then prove local solution branches can be extended into large-amplitude periodic traveling-wave solutions of \eqref{TWEqn}, and finally we discuss how to numerically approximate solutions along the (global) bifurcation curve.    

\subsection{Local Bifurcation}

We begin by recalling the results in \cite{OstrovskyMI} concerning the bifurcation of $2\pi/\kappa$-periodic solutions of \eqref{TWEqn} from the trivial state, $f=0$.   To this end, moving forward we assume throughout that $m(\kappa)$ satisfies the following hypotheses:
\begin{enumerate}
\item[(H1)] $m(\kappa)$ is real-valued, even, and smooth for $\kappa>0$. 
%, and (without loss of generality) that $m(0)=1$;
\item[(H2)] There exists constants $C_1,C_2>0$ and $\alpha\geq -1$ such that
\begin{equation}
C_1\kappa^\alpha\leq |m(\kappa)|\leq C_2\kappa^\alpha,
\end{equation}
for all $\kappa\gg 1$.
\end{enumerate}
Additionally, we add the following non-degeneracy condition on the wave numbers $k$ considered:
\begin{enumerate}
\item[(H3)] A wave number $\kappa>0$ satisfies (H3) if 
\begin{equation}
\kappa^2\left(m(\kappa n)-m(\kappa)\right)\neq\frac{\gamma(n^2-1)}{\beta n^2},
\end{equation}
for each $n=2,3,4,\ldots$.
\end{enumerate}
As discussed in \cite[Remark 1.2]{OstrovskyMI}, the above hypotheses are essential in the proof of the existence of periodic solutions of \eqref{TWEqn} via a Lyapunov-Schmidt argument.  In particular, (H3) rules out a linear resonance between the fundamental ($n=1$) and a higher harmonic.  

We begin our existence study by considering the bifurcation of periodic solutions of \eqref{TWEqn} from the trivial state $f=0$.   Throughout we choose to work on classical periodic Sobolev spaces $H^s_{\rm per}(0,2\pi/\kappa)$ with $s>1/2$, noting in particular that such functions have absolutely convergent Fourier series.  Additionally, we will make use of the sector $H^s_{\rm per,e}(0,2\pi/\kappa)$ of even functions in $H^s_{\rm per}(0,2\pi/\kappa)$, noting in particular that Hypothesis (H1) 
implies that $\mathcal{M}$ maps even functions to even functions.  Given this formalism, we recall the following result.

\begin{lemma}[\cite{OstrovskyMI}]\label{L:stokes}
Suppose that the symbol $m(\cdot)$ satisfies the hypotheses (H1)-(H2).  For all wave numbers $\kappa>0$ satisfying $(H3)$ there exists a one parameter family of solutions of \eqref{TWEqn} given by $u(x,t) = f(a;\kappa)\left(k(x-c(a;\kappa)t)\right)$ for $a\in\RM$ and $|a|$ sufficiently small; $f(a;\kappa)(\cdot)$ is $2\pi/\kappa$-periodic, even, and smooth in its argument, and $c(a;\kappa)$ is even in $a$; $f(a;\kappa)$ and $c(a;\kappa)$ depend analytically on $a$ and $\kappa$.  Moreover, these solutions can be expanded as
\begin{equation}
f(a;\kappa)(z) = a\cos(\kappa z) + a^2 A_2(\kappa)\cos(2\kappa z)+\mathcal{O}(a^3),
\end{equation}
in $H^s_{\rm per,e}(0,2\pi/\kappa)$ and
\begin{equation}
c(a;\kappa) = c_0(\kappa)+a^2A_2(\kappa)+\mathcal{O}(a^4),
\end{equation}
in $\RM$ as $a\to 0$, where 
\begin{equation}
c_0(\kappa)=\frac{\gamma}{\kappa^2}+\beta m(\kappa),
\end{equation}
and
\begin{equation}
A_2(\kappa) = \frac{2\kappa^2}{3\gamma+4\beta \kappa^2(m(\kappa)-m(2\kappa))}.
\end{equation}
\end{lemma}

\begin{remark}
The above constructs, for each $\kappa>0$, a local branch of $2\pi/\kappa$-periodic solutions of \eqref{TWEqn}.  In later sections we will be concerned with $L$-periodic solutions for a fixed $L>0$.  Clearly Lemma \ref{L:stokes} provides local branches of $L$-periodic solutions provided that $\kappa=2\pi k/L$ for some $k\in\NM$.
\end{remark}

\begin{remark}
It is worth noting that the hypotheses (H1) and (H2) above are slightly different than those given in \cite{OstrovskyMI}.  Indeed, in \cite{OstrovskyMI} the hypotheses (H1) additionally required that $m(0)=1$, while hypotheses (H2) did not include the absolute values around $m(\kappa)$.  Upon a careful inspection of the proofs in \cite{OstrovskyMI}, however, it can be seen that none of the formulas nor the results require that $m(0)=1$ and hence this restriction may be removed.  This should not be surprising since all solutions of the dispersion-generalized Ostrovsky equation have mean zero and the quantity $m(0)$ would only arise when the dispersive operator $\mathcal{M}$ acts on a non-zero constant.  Furthermore, the hypothesis (H2) is only used in \cite{OstrovskyMI} to guarantee that 
$\mathcal{M}:H^s_{\rm per}(0,2\pi)\to H^{s-\alpha}_{\rm per}(0,2\pi)$, a mapping property which clearly does not depend on the sign of $m(\kappa)$ as $\kappa\to\infty$.  Thus, all of the bifurcation and stability results in \cite{OstrovskyMI} continue to hold (and, in fact, only depend upon) the hypotheses (H1)-(H3) above.
\end{remark}

\begin{figure}[t!]
    \begin{center}
        \includegraphics[width=12cm]{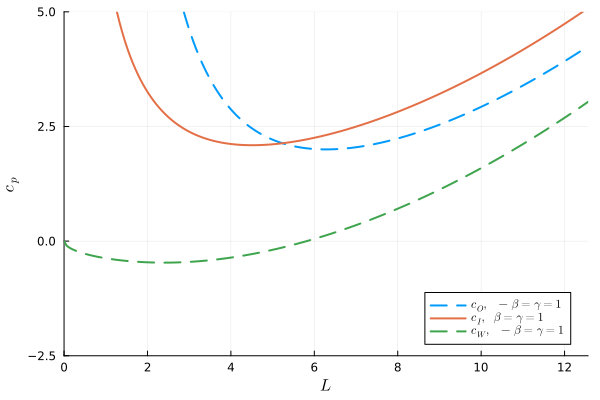}
        \caption{Plots of the linear phase speeds versus $L$ with $k=1$ for the Ostrovsky, ILW, and Whitham versions of the dgO equation when nonmonotonic.}
        \label{LinearSpeedsPlotLLL}
    \end{center}
\end{figure}

Before continuing, a brief discussion about the role of the condition (H3) in the above result is in order.  The proof of Lemma \ref{L:stokes} relies on an elementary Lyapunov-Schmidt argument, requiring in particular that the linear operator
\begin{equation}
\mathcal{L}:=\left(-c+\beta\mathcal{M}\right)\partial_z^2-\gamma,
\end{equation}
coming from linearizing \eqref{TWEqn} about the trivial state $f=0$, has a one-dimensional kernel when acting on $H^s_{\rm per,e}(0,2\pi/\kappa)$ .  
Requiring that $\mathcal{L}\cos(\kappa z)=0$ follows from the choice of linear phase speed $c_0(\kappa)$.  A direct calculation shows that
\begin{equation}
\mathcal{L}\cos\left(\kappa nz\right)=0~~{\rm if~and~only~if}~~c_0(\kappa n) = c_0(\kappa).
\end{equation}
In particular, while $2\pi/\kappa$-periodic kernel of $\mathcal{L}$ is generically one-dimensional, it will have dimension two precisely when $c_0(\kappa n)$ is in resonance with $c_0(\kappa)$.  By a direct calculation, we see that a wave number $\kappa>0$ satisfies condition  (H3)  \emph{precisely} when $c_0(n\kappa)\neq c_0(\kappa)$ for every $n=2,3,4,\ldots$, and hence condition (H3) can only fail when the linear phase speed $c_0(\cdot)$ has a turning point on $(0,\infty)$.  More precisely, if the mapping $c_0(z)$ is monotone for $z>0$, then such linear resonances are impossible.  The linear phase speeds of the Ostrovsky equation with $\beta>0$, the ILW-Ostrovsky equation with $\beta<0$, and the Whitham-Ostrovsky equation with $\beta>0$ are monotone increasing and therefore linear resonances are impossible.  Figure \ref{LinearSpeedsPlotLLL} contains plots of the linear phase speeds versus the period $L=2\pi/\kappa$ in the non-monotone cases.  The local minima occurs for the classical Ostrovsky equation with $-\beta=\gamma=1$ at $L=2\pi$, for the ILW-Ostrovsky with $\beta=\gamma=1$ at $L\approx4.51$, and for the Whitham-Ostrovsky equation with $-\beta=\gamma=1$ at $L\approx2.39$.  Thus, when $L>2\pi$, $L>4.51$, and $L\in(2.39,5.82)$ in these cases, respectively, there are two linear modes that have the same phase speed.

\begin{remark}
The rigorous existence theory of multi-phase solutions (as well as genuine Wilton-ripples) is currently under investigation by the authors and will hopefully be reported in a forthcoming work.  In the context of the capillary-Whitham equation, see~\cite{EJMR19,EEV12,EW15} for related analysis and~\cite{RK2017,STWhitham} for related numerics.
\end{remark}

Note that when such a linear resonance occurs, for example, when $c_0(\kappa)=c_0(n\kappa)$ for some $n=2,3,4,\ldots$, then \eqref{TWEqn} should admit an asymptotically small, $2\pi/\kappa$-periodic solution which, to leading order in the amplitude $a$, is a linear combination of $\cos(\kappa z)$ and $\cos(n\kappa z)$.  In particular,  such solutions would generally not be monotone, and hence it seems reasonable to expect that the possibility that (H3) could fail for some $k>0$  is related to the existence of multi-phase (and hence non-monotone) periodic solutions of \eqref{TWEqn}.  This plays out in our analysis and numerics below: for appropriate $L$ values in the case of the classical Ostrovsky and Whitham-Ostrovsky equations there are non-monotone solutions when $\beta<0$, while for the ILW-Ostrovsky equation there are multi-phase solutions when $\beta>0$.

\subsection{Global Continuation}\label{Sec:Cont}

Our goal now is to extend the local bifurcation branches constructed above to produce large-amplitude periodic traveling-wave solutions of \eqref{OEqn}.  As an initial observation, we note that depending on the choice of $\mathcal{M}$, it is possible that \eqref{TWEqn} may or may not admit smooth periodic solutions with arbitrary amplitude.  Indeed, suppose that \eqref{TWEqn} is considered on a space of $L$-periodic functions and, for now, that $\mathcal{M}$ is a Fourier multiplier satisfying
\begin{equation}
\mathcal{M}:H^s_{\rm per}(0,L)\to H^{s-\alpha}_{\rm per}(0,L),~~s\geq 1
\end{equation}
for some $\alpha\geq -1$.  The next result essentially states that all periodic solutions of \eqref{TWEqn} are smooth when $\alpha>0$, and if $-1\leq\alpha<0$ then solutions may develop a singularity.

\begin{proposition}\label{P:smooth}
Suppose that $f\in H^2_{\rm per}(0,L)$ is a solution of \eqref{TWEqn} for some $c\in\RM$.  If $\alpha>0$ then we necessarily have $f\in H^\infty_{\rm per}(0,L)$.  If $-1\leq\alpha<0$, then  $f\in H^\infty_{\rm per}(0,L)$ provided $2f-c$ is uniformly bounded away from zero.
\end{proposition}

\begin{proof}
The idea is to express the highest order ``derivative'' in terms of lower order ``derivatives.''  In the case where $\alpha>0$, we rewrite \eqref{TWEqn} as
\begin{equation}\label{e:high_der1}
\mathcal{M}f^{\prime\prime}=\gamma f + \left(cf -f^2\right)^{\prime\prime}
\end{equation}
and see that if $f\in H^2_{\rm per}(0,L)$ solves \eqref{TWEqn} then $\mathcal{M}f''\in L^2_{\rm per}(0,L)$, and
hence $f\in H^{2+\alpha}_{\rm per}(0,L)$.  By a bootstrap argument, it follows for such $\mathcal{M}$ with $\alpha>0$ that $f\in H^\infty_{\rm per}(0,L)$, and hence that $f$
is smooth.

On the other hand, if $-1\leq \alpha<0$, meaning that $\mathcal{M}$ improves the smoothness of the operand, then rewriting \eqref{TWEqn} as
 \begin{equation}\label{e:high_der2}
 f^{\prime\prime}=\frac{\gamma f - \mathcal{M}f^{\prime\prime}-2\left(f^{\prime}\right)^2}{2f-c}
 \end{equation}
and using similar arguments as above, we see that $f$ is necessarily smooth so long as $2f-c\neq 0$.  Indeed, recalling that $-1\leq\alpha<0$ it follows that if $f\in H^s_{\rm per}(0,L)$ then
\begin{equation}\label{e:high_der2_bd}
\gamma f - \mathcal{M}f^{\prime\prime}-2\left(f^{\prime}\right)^2\in H^{s-2+|\alpha|}_{\rm per}(0,L),
\end{equation}
and hence $f\in H^{s+|\alpha|}_{\rm per}(0,L)$.  The result follows by a bootstrap argument.
\end{proof}

\begin{remark}
From Proposition \ref{P:smooth}, we know that all periodic solutions  for the classical Ostrovsky and ILW-Ostrovsky equations are necessarily smooth, and hence it is natural to expect that the local bifurcation branches constructed in Lemma \ref{L:stokes} can be extended globally into solution branches that never terminate.  In the case of the Whitham-Ostrovsky equation (corresponding to $\alpha=\frac{1}{2}$), however, it is natural to expect that the local solution branches from Lemma \ref{L:stokes} can be extended globally into branches that may terminate when the branch intersects the curve $f=\frac{c}{2}$.  Note that this is consistent with known results for the classical Whitham equation: see \cite{EK,Whithamcusp}.  These expectations are consistent with our numerical results presented in the next section.
\end{remark}

We now seek to extend the local bifurcation curves from Lemma \ref{L:stokes} to global ones by means of the analytic bifurcation theory pioneered by Dancer~\cite{Dan73,Dan732} and further developed by Buffoni and Toland~\cite{BT03}.   
 To this end, set $m:=\max\{2,2+\alpha\}$, where $\alpha\geq -1$ is as in (H2), and define the function 
\begin{equation}
G:H^m_{\rm per}(0,L)\times[0,\infty)\to L^2_{\rm per}(0,L),
\end{equation}
by
\begin{equation}
G(f,c) = -cf^{\prime\prime}+\beta\mathcal{M}f^{\prime\prime}+\left(f^2\right)^{\prime\prime}-\gamma f.
\end{equation}
Further, define 
\begin{equation}\label{e:U_def}
\mathcal{U}:=
\left\{\begin{aligned}
&\left\{(f,c)\in H^m_{\rm per}(0,L)\times[0,\infty):f<c/2\right\},~~{\rm if}~~-1\leq\alpha<0,\\
&\left\{(f,c)\in H^m_{\rm per}(0,L)\times[0,\infty)\right\},~~{\rm if}~~\alpha>0,
\end{aligned}\right.
\end{equation}
and the associated set of solutions
\begin{equation}
\mathcal{S}:=\left\{(f,c)\in\mathcal{U}:F(f,c)=0\right\}.
\end{equation}
In order to apply the analytic global bifurcation theory of Buffoni \& Toland, we require the following technical lemma.

\begin{lemma}[Compactness]\label{L:compact}
If $\alpha\geq -1$ and $\alpha\neq 0$, then closed and bounded subsets of $\mathcal{S}$ are compact in $H^m_{\rm per}(0,L)\times\RM$.
\end{lemma}

\begin{remark}
Note that we are primarily motivated by specific models, namely the classical Ostrovsky, the ILW-Ostrovsky, and the Whitham-Ostrovsky, all of which satisfy (H1)-(H3) with $\alpha\neq 0$.  As such, for ease we ignore the $\alpha=0$ case.
\end{remark}

\begin{proof}
Let $\mathcal{K}\subset\mathcal{S}\subset H^m_{\rm per}(0,L)\times \RM$ 
be closed and bounded,
and let $\{(f_j,c_j)\}$ be a sequence in $\mathcal{S}$.  
Since $\left\{c\in\RM:(f,c)\in\mathcal{K}\right\} $
is closed and bounded in $\RM$, it is clearly compact and hence  the sequence $\{c_j\}$ has a 
convergent subsequence in $\RM$.  Further, since  $\left\{f\in H^m_{\rm per}(0,L):(f,c)\in\mathcal{K}\right\} $
is bounded, the sequence $\{f_j\}$ has a weakly convergent subsequence in $H^m_{\rm per}(0,L)$.  Thus,
there exists a $(f,c)\in\mathcal{S}$ and a subsequence $\{(f_{j_{\ell}},c_{j_{\ell}})\}$ such that
$c_{j_\ell}\to c$ and $f_{j_{\ell}}\rightharpoonup f$ in $H^m_{\rm per}(0,L)$.  To show
that $(f,c)\in\mathcal{S}$, we consider the cases $\alpha>0$ and $-1\leq\alpha<0$ separately.

We first consider the case when $\alpha>0$.  
Since weakly convergent sequences are bounded it follows
from \eqref{e:high_der1} that the sequence $\{\mathcal{M}f_{j_\ell}''\}$ is bounded in $L^2_{\rm per}(0,L)$, and
hence that $\{f_{j_\ell}\}$ is in fact a bounded sequence in $H^{2+\alpha}_{\rm per}(0,L)$.  Since the embedding
$H^{m+\alpha}_{\rm per}(0,L)\subset H^m_{\rm per}(0,L)$ is compact we see, after possibly
passing to a further subsequence, that $f_{j_\ell}\to f$ in $H^m_{\rm per}(0,L)$.  Additionally,
since $\mathcal{S}$ is closed in $H^m_{\rm per}(0,L)\times\RM$ we clearly
have that $(f,c)\in\mathcal{S}$.  It follows
that the original sequence $\{(f_j,c_j)\}$ has a convergent subsequence in $H^m_{\rm per}(0,L)\times\RM$,
thus establishing the compactness of $\mathcal{S}$ in $H^m_{\rm per}(0,L)\times\RM$.

The case when $-1\leq\alpha<0$ is similar.  Indeed, using \eqref{e:high_der2} and, in particular,
\eqref{e:high_der2_bd}, it follows that the sequence $\{f_{j_\ell}\}$ is bounded in $H^{m+|\alpha|}_{\rm per}(0,L)$.
By the compactness of the embedding $H^{m+|\alpha|}_{\rm per}(0,L)\subset H^{m}_{\rm per}(0,L)$
it follows, after possibly passing to a further subsequence, that $f_{j_\ell}\to f$ in $H^m_{\rm per}(0,L)$, 
thus establishing compactness of $\mathcal{S}$ in $H^m_{\rm per}(0,L)\times\RM$ as above.
\end{proof}

The next result relies on the analytic global bifurcation theory of Buffoni \& Toland \cite{BT03} to show that the local branches of solutions in Lemma \ref{L:stokes} can be extended globally.

\begin{proposition}\label{P:global}[Global Bifurcation]
Let $\kappa>0$ be fixed and set $L=2\pi/\kappa$.  The local bifurcation curves $a\mapsto\left(f(a;\kappa),c(a;\kappa)\right)$ of solutions to \eqref{TWEqn}constructed in Lemma \ref{L:stokes} extend to global continuous curves of solutions $[0,\infty)\to \mathcal{S}$.  Additionally, one of the following alternatives hold:
\begin{itemize}
\item[(i)] $\|f(a;\kappa)(\cdot)\|_{H^m_{\rm per}(0,L)}$ becomes unbounded as $a\to\infty$.
\item[(ii)] The pair $\left(f(a;\kappa),c(a;\kappa)\right)$ approaches the boundary of $\mathcal{S}$ as $a\to\infty$.
\item[(iii)] The function $a\mapsto\left(f(a;\kappa),c(a;\kappa)\right)$ is $T$-periodic for some finite $T>0$.
\end{itemize}
\end{proposition}

\begin{proof} 
From the analytic global bifurcation theory outlined in \cite[Theorem 9.1.1]{BT03}, this result is an immediate consequence of Lemma \ref{L:compact} provided that the mapping $a\mapsto c(a;k)$ is not identically constant for $|a|\ll 1$.  However, this latter condition is obvious from  Lemma \ref{L:stokes} and the fact 
that $A_2(\kappa)\neq 0$ for all $\kappa>0$.  
\end{proof}

Before continuing, several notes are in order.  First, we note from the definition of $\mathcal{U}$ in \eqref{e:U_def}  that Alternative (ii) in Proposition \ref{P:global} can only occur when $-1\leq\alpha<0$.  As a result, while we do not rule out the Alternative (iii) for $\alpha>0$, it is natural to expect that in the cases of the classical Ostrovsky equation and the ILW-Ostrovsky equation that the local bifurcation branches from Lemma \ref{L:stokes} extend globally a curve of solutions with unbounded amplitude (i.e. Alternative (i) must occur).  On the other hand, for the Whitham-Ostrovsky equation it is natural to expect that the global branches will terminate into a singular (cusped) wave when the branch intersects the curve $f=c/2$.  This is precisely the situation for the classical Whitham equation where, in fact, authors have proven the existence of a highest cusped wave at the end of the global bifurcation branch. For details, see \cite{EK,Whithamcusp}.  Although we do not work out all the details here it is natural to expect that a similar phenomena occurs for the Whitham-Ostrovsky equation, and we hope that future researchers investigate this point in detail.

\subsection{Numerical Approximation of Periodic traveling-wave Solutions}

With the above preliminaries established, we now detail our numerical procedure for extending the local bifurcation curves constructed in Lemma \ref{L:stokes}.  To this end, for a fixed $L>0$ we aim to solve \eqref{TWEqn} approximately in the class of $L$-periodic functions by assuming $f$ has a (truncated) Fourier series expansion of the form
\begin{equation}
    f(\xi)=\sum_{k=-N}^{N} \widehat{f}(k)\exp\left(\frac{2\pi ik\xi}{L}\right),
    \label{fForm}
\end{equation}
where $N$ is a large positive integer and the $\widehat{f}$ are complex constants.  Due to the invariance of \eqref{OEqn} under spatial translations, we assume without loss of generality that $f$ is even.  This establishes $\widehat{f}(-k)=\widehat{f}(k)$ for $k=1,\dots,N$.  Additionally, in order for equation (\ref{OEqn}) to have nonsecular periodic solutions, we need to require $\widehat{f}(0)=0$.  Substituting (\ref{fForm}) into (\ref{TWEqn}) and simplifying gives the following system of equations
\begin{equation}
    \left(c\left(\frac{2\pi k}{L}\right)^2-\beta \left(\frac{2\pi k}{L}\right)^2 m\left(\frac{2\pi k}{L}\right)-\gamma\right)\widehat{f}(k)-\left(\frac{2\pi k}{L}\right)^2\sum_{j=-N+k}^{N}\widehat{f}(k-j)\widehat{f}(j)=0,
%    ,\hspace*{0.5cm}%\text{for $k=1,2,\dots,N$}. 
\label{NewtonSystem}
\end{equation}
for $k=1,2,\dots,N$.  For a given $L$, this is a system of $N$ equations and $(N+1)$ unknowns.  The unknowns are $c$ and the Fourier coefficients, $\widehat{f}(1),\dots,\widehat{f}(N)$.  

Note that small-amplitude, $L$-periodic solutions to the above system can be found  by using the linear phase speed $c_0(0;k)$ for the asymptotically small waves given in Lemma \ref{L:stokes} with  $k=2\pi/L$ and then using Newton's method.  These small-amplitude solutions naturally approximate the asymptotically small-amplitude solutions constructed in Lemma \ref{L:stokes}.  Larger-amplitude solutions then can be found from the small-amplitude solutions by incrementing or decrementing $c$ and using Newton's method.  In this way, we numerically extend the local bifurcation branches constructed in Lemma \ref{L:stokes}, thereby obtaining ``global" bifurcation branches of $L$-periodic solutions.  The results of these numerical continuations are discussed in Section \ref{SectionResults}.

\section{Stability of Traveling-Wave Solutions}
\label{SectionStab}

We now turn our attention to the stability of periodic traveling-wave solutions of the dispersion generalized Ostrovsky equation \eqref{OEqn}.  As discussed in the introduction, the stability of such small waves in the absence of rotation (hence as periodic traveling-wave solutions of the dispersion generalized Whitham equation \eqref{e:Whitham}) has been studied by a number of authors.  For the classical Whitham equation for surface water waves, this analysis was carried out by Hur \& Johnson~\cite{HurJohnson2015}, where they proved that small-amplitude traveling-wave solutions of the classical Whitham equation are stable with respect to the modulational instability\footnote{Defined essentially as a spectral instability in an arbitrary small neighborhood of the origin in the spectral plane.  Although technically, MI stability/instability additionally pertains to both small spectral parameter $\lambda$ and small Floquet exponent $\mu$, to be defined later.} when $L_c>5.48$ (or $k_c<1.146$) and are unstable with respect to the MI when $L_c<5.48$ (or $k_c>1.146$).  Sanford {\emph{et al.}}~\cite{Sanford2014} numerically corroborated this threshold and showed that all large-amplitude traveling-wave solutions of the Whitham equation are unstable regardless of their wavelength.  Carter~\cite{WhithamNearExtreme} showed that near-extreme solutions to the Whitham equation are unstable with respect to co-periodic (superharmonic) perturbations.  Such perturbations have the same period as the solution.  While these analyses were technically restricted to the classical Whitham equation for surface water waves, they were later extended to dispersion generalized models (in the absence of fluid rotation) of the form \eqref{e:Whitham} by several authors: see, for example, \cite{STWhitham,CVWhitham,Dinvay,Hur2015,vorW}.

Incorporating the additional effect of fluid rotation, Bhavna {\emph{et al.}}~\cite{OstrovskyMI} extended the above work by considering the existence and stability of asymptotically small periodic traveling-wave solutions of the dgO equation.  They proved that if the spatial period of the solution is less than a critical value, $L_c$, then small-amplitude solutions of the dgO equation are unstable with respect to modulational instabilities (MI).  The cutoff values they found for the versions of the dgO equation we consider herein are:
\begin{itemize}
    \setlength\itemsep{-2pt}
    \item{Classical Ostrovsky case with $\beta=\gamma=1$, $L_c=2\pi\sqrt[4]{3}$.}
    \item{Classical Ostrovsky case with $-\beta=\gamma=1$, $L_c=2\pi\sqrt{2}$.}
    \item{ILW-Ostrovsky case with $\beta=\gamma=1$, $L_c\approx6.31$.}
    \item{ILW-Ostrovsky case with $-\beta=\gamma=1$, $L_c\approx5.94$.}
    \item{Whitham-Ostrovsky case with $\beta=\gamma=1$, $L_c\approx1.68$.}
    \item{Whitham-Ostrovsky case with $-\beta=\gamma=1$, $L_c\approx3.21$.}
\end{itemize}

We note the results for the classical Ostrovsky equation already demonstrate the impact of the rotational term, since all periodic traveling-wave solutions to the KdV equation are spectrally stable regardless of their period or wave height. Additionally, Bhavna {\emph{et al.}}~\cite{OstrovskyHF} proved that if $L<\pi\sqrt{2}$, then small-amplitude periodic traveling-wave solutions of the Ostrovsky equation with $-\beta=\gamma=1$ are unstable with respect to high-frequency instabilities\footnote{Defined essentially as spectral instabilities not occurring near the origin in the spectral plane.} (HFI).  We note that the sign convention used in~\cite{OstrovskyHF} is different than what we use herein.

In the spirit of Section \ref{BifContComp}, the goal of this section is to extend the works \cite{OstrovskyHF,OstrovskyMI} on asymptotically small periodic traveling-waves and to study the spectral stability of large-amplitude periodic traveling-wave solutions of the dgO equation \eqref{OEqn}.  Said differently, this section can be seen as an extension to the rotational case of the various works studying \eqref{e:Whitham} described above.  In order to understand the dynamic stability of the traveling-wave solutions constructed in Section \ref{BifContComp}, we begin by discussing some general preliminaries regarding the stability of periodic traveling-wave solutions of \eqref{OEqn}.  We close this section by describing how we numerically approximate the stability spectra about a given periodic traveling-wave solution.  Our numerical results (for both existence
and stability of solutions) will be presented in the next section.

We now aim to study the spectra of the linearization of \eqref{OEqn} about such smooth periodic traveling-waves.  Let $f(x-ct)$ be an $L$-periodic, smooth periodic traveling-wave solution of \eqref{OEqn}.  Make the change of variables
\begin{equation}\label{COV}
\xi=x-ct,~~~\tau=t,
\end{equation} 
to enter a coordinate frame moving with the velocity of the traveling-wave solution.  Entering this coordinate frame renders the periodic profile $f$ a stationary solution of
\begin{equation}
    \left(u_\tau-cu_\xi+\beta\mathcal{M}u_{\xi}+\left(u\right)^2_\xi\right)_\xi=\gamma u.
    \label{OMoving}
\end{equation}
To linearize \eqref{OMoving} about $f$, we consider a perturbed solution of the form
\begin{equation}
    u_{pert}(\xi,\tau)=f(\xi)+\epsilon v(\xi,\tau)+\mathcal{O}(\epsilon^2),
    \label{PertSoln}
\end{equation}
where we require that $v(\cdot,t)\in L^2(\RM)$ for each $t>0$ for which it is defined.  Substituting (\ref{PertSoln}) into (\ref{OMoving}) and linearizing gives
\begin{equation}
    \left(v_\tau-cv_\xi+\beta\mathcal{M}v_{\xi}+\left(fv\right)_\xi\right)_\xi=\gamma v.
    \label{LinearProb}
\end{equation}
Since this equation is autonomous in $\tau$, without loss of generality we may decompose the perturbation as
\begin{equation}
    v(\xi,\tau)=V(\xi)\mbox{e}^{\lambda\tau}+c.c.,
    \label{vForm}
\end{equation}
where $V$ is a complex-valued function in $L^2(\RM)$, $\lambda\in\CM$ is a spectral parameter, and $c.c.$ stands for complex conjugate.  This leads to the spectral problem
\begin{equation}
    cV^{\prime\prime}-\beta\mathcal{M} V^{\prime\prime}+\gamma V-2fV^{\prime\prime}-4f^{\prime}V^{\prime}-2f^{\prime\prime}V=\lambda V^{\prime}.
    \label{EvalProb}
\end{equation}
posed on $L^2(\RM)$. Heuristically, if \eqref{EvalProb} has a nontrivial solution $V\in L^2(\RM)$ for some $\lambda\in\CM$ with positive real part, then this leads to a perturbation of the form \eqref{vForm} that grows exponentially in $\tau$ and hence the underlying solution $f$ is said to be unstable (and the real part of $\lambda$ gives the growth rate of the instability).  However, in the present context, since \eqref{EvalProb} has $L$-periodic coefficients (through its dependence on $f$), it turns out by Floquet theory that \eqref{EvalProb} can never admit a nontrivial solution in $L^2(\RM)$.  Indeed, by Floquet theory solutions of the linear, periodic coefficient ODE \eqref{EvalProb} are necessarily of the form
\begin{equation}\label{Floq_soln}
V(\xi) = e^{p\xi}W(\xi)
\end{equation}
for some $p\in\CM$ and some $L$-periodic function $W$.  It is then immediate that if a solution $V$ of the form \eqref{Floq_soln} decays as $\xi\to\infty$ then it must necessarily grow as $\xi\to-\infty$ (and vise versa).  As such, nontrivial solutions to \eqref{EvalProb} can at best be bounded, greatly complicating the spectral theory associated with equation \eqref{EvalProb}.

Said more precisely, we note that the $L^2(\RM)$-spectrum associated with \eqref{EvalProb} is entirely essential, containing no isolated eigenvalues of finite multiplicity: see, for example, \cite{BHJ16,JOP26}.  Indeed, one can show that $\lambda\in\CM$ belongs to the $L^2(\RM)$-spectrum for \eqref{EvalProb} if and only if there exists a so-called ``Bloch, or Floquet, parameter" $\mu\in[-\pi/L, \pi/L)$ such that \eqref{EvalProb} has a nontrivial, bounded solution satisfying
\begin{equation}\label{e:bloch_translate}
V(\xi+L) = e^{i\mu L}V(\xi),
\end{equation}
for all $\xi\in\RM$.  Noting that any perturbation $V$ satisfying \eqref{e:bloch_translate} can be decomposed as
\begin{equation}\label{VForm2}
V(\xi) = e^{i\mu\xi}\sum_{j=-\infty}^{\infty}\widehat{V}(j)e^{2\pi ij\xi/L},
\end{equation}
for some $\mu\in[-\pi/L,\pi/L)$ and some sequence $\{\widehat{V}(j)\}_{j\in\ZM}$ of complex numbers in $\ell^2(\ZM)$.  In summary, a given $\lambda\in\CM$ is in the $L^2(\RM)$ spectrum for the spectral problem \eqref{EvalProb} if and only if there exists a nontrivial solution to \eqref{EvalProb} of the form \eqref{VForm2} for some $\mu\in[-\pi/L,\pi/L)$ and some sequence $\{\widehat{V}(j)\}_j\in\ell^2(\ZM)$.  In particular, the $L^2(\RM)$ spectrum associated to \eqref{EvalProb} can be determined by finding, for each $\mu\in[-\pi/L,\pi/L)$, the set of all $\lambda\in\CM$ (which will form a discrete set) where \eqref{EvalProb} has a nontrivial solution of the form \eqref{VForm2}, and then taking the union of such $\lambda$ over all $\mu\in[-\pi/L,\pi/L)$.  The above procedure will produce continuous curves in the complex plane, and these curves are precisely the $L^2(\RM)$ spectrum associated to \eqref{EvalProb}.  For more details see \cite[Section 4]{BHJ16} and \cite[Appendix A]{JOP26}

\begin{remark}
Due to the non-invertibility of $\partial_x$ on $L^2(\RM)$, due to the entire imaginary axis coinciding with its essential spectrum, the problem \eqref{EvalProb} cannot be reduced to a standard spectral problem for a linear differential or pseudo-differential operator.  Rather, \eqref{EvalProb} must be considered as a spectral problem for a so-called linear operator pencil.  While the spectral theory for linear operator pencils is similar to the classical theory for closed, densely defined linear operators, there are subtle and important differences.  Interested readers are encouraged to consult, for example, \cite[Appendix A]{JOP26} as well as the works \cite{GGK90,MP15}.
\end{remark}

To numerically approximate the $L^2(\RM)$ spectrum associated with \eqref{EvalProb}, we must naturally start by numerically approximating the $L$-periodic solutions of \eqref{TWEqn}, as discussed in the previous section.  From \eqref{fForm}, this will result in the determination of the $(2N+1)$ complex numbers $\{\widehat{f}(k)\}_{|k|\leq N}$.  We can then approximate the bounded solutions of \eqref{EvalProb} by the truncated series
\begin{equation}
    V(\xi)=\mbox{e}^{i\mu\xi}\sum_{j=-N}^{N}\widehat{V}(j)\mbox{e}^{2\pi ij\xi/L},
    \label{VForm}
\end{equation}
where $\mu\in[-\frac{\pi}{L},\frac{\pi}{L})$ and where $\{\widehat{V}(j)\}_{|j|\leq N}$ is a finite collection of complex numbers.  Substituting (\ref{VForm}) into (\ref{EvalProb}) and rearranging yields the $(2N+1)$-dimensional linear system of equations
\begin{equation}
    \widehat{\mathcal{L}}\widehat{\mathcal{V}}=\lambda\widehat{\mathcal{Q}}\widehat{\mathcal{V}},
    \label{GenEvalProb}
\end{equation}
where $\widehat{\mathcal{V}}=(\widehat{V}(-N),\widehat{V}(-N+1),\dots,\widehat{V}(N))^T$ is a vector in $\CM^{2N+1}$, $\widehat{\mathcal{L}}$ is the dense $(2N+1)$-dimensional square matrix with elements 
\begin{equation}
    \widehat{\mathcal{L}}_{jk}=  \begin{cases} 
        \left(-c+\beta m(p_j)\right)(p_j(\mu))^2+\gamma, & j=k, \\
        2(p_j(\mu))^2\widehat{f}(j-k), & j\ne k,
     \end{cases}
    \label{LHat}
\end{equation}
where $j,k=1,\dots,(2N+1)$, where $\{\widehat{f}(k\}_{|k|\leq N}$ are the Fourier coefficients of the numerically approximated $L$-periodic solution, $p_j(\mu)=\frac{2\pi}{L}(-N-1+j+\mu)$, and $\widehat{\mathcal{Q}}$ is the diagonal matrix with elements $\widehat{\mathcal{Q}}_{jj}=ip_j(\mu)$.  Note that when $\mu\ne0$, the matrix $\mathcal{Q}$ is trivially invertible and hence, for such $\mu$, it is computationally advantageous to rewrite (\ref{GenEvalProb}) as the following standard matrix eigenvalue problem
\begin{equation}
    \widehat{\mathcal{Q}}^{-1}\widehat{\mathcal{L}}\widehat{V}=\lambda\widehat{V}.
\end{equation}
The above reformulation is not possible at $\mu=0$, however, since $p_{N+1}(0)=0$, and hence for the $\mu=0$ case one must solve the system \eqref{GenEvalProb} directly.  The results of these numerical computations will be discussed below.

\section{Numerical Results}
\label{SectionResults}

In this section, we present the results from our numerical computations regarding the existence and stability of periodic traveling-wave solutions to the classical Ostrovsky, ILW-Ostrovsky, and Whitham-Ostrovsky equations.  These equations come from (\ref{OEqn}) with $m(k)=-k^2$, $m(k)=k\coth(k)$, and $m(k)=\sqrt{\tanh(k)/k}$, respectively.  We note that these specific models are considered strictly by choice.  One could implement the numerical schemes described in Sections \ref{BifContComp} and \ref{SectionStab} for any model of the form \eqref{OEqn} assuming the dispersive symbol $m(k)$ satisfies the hypotheses (H1)-(H3).  Additionally, we note that by scaling it is enough to consider these models with $\gamma=1$ and $\beta=\pm 1$.

\subsection{Classical Ostrovsky Equation}

We begin by considering the classical Ostrovsky equation \eqref{e:ost}, which can be considered a modification of the classical KdV equation \eqref{KdV} that incorporates the effect of background fluid rotation.  By the theoretical results in Section \ref{Sec:Cont}, we expect that all periodic traveling-wave solutions to be smooth.

\subsubsection{Ostrovsky Case with $\beta=\gamma=1$}

\begin{figure}
    \begin{center}
        \includegraphics[width=12cm]{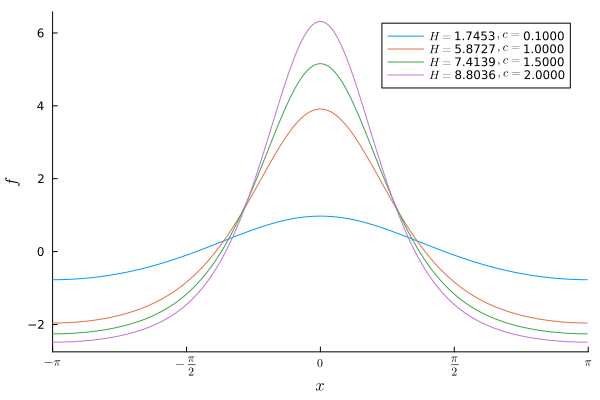}
        \caption{Plots of $2\pi$-periodic traveling-wave solutions to the classical Ostrovsky equation with $\beta=\gamma=1$.  The wave heights, $H$, and speeds, $c$, are included in the legend.}
        \label{OstppSolnsPlot}
    \end{center}
\end{figure}

Figure \ref{OstppSolnsPlot} includes plots of $2\pi$-periodic traveling-wave solutions to the Ostrovsky equation with $\beta=\gamma=1$.  Solutions with other periods look qualitatively similar.  Consistent with Propositions \ref{P:smooth} and \ref{P:global}, all solutions are smooth and there does not appear to be a solution with maximal wave height\footnote{We define wave height, $H$, to be the vertical distance between the crest and the trough of a solution.} for solutions of any period.  In particular, as wave height increases the solutions do not appear to limit to a solution with a corner (as in the Euler equations~\cite{EulerSteepestWave,Plotnikov,Stokes}) or a cusp (as in the Whitham equation~\cite{WhithamNearExtreme,Whithamcusp}).  Finally, the speed of the solution increases monotonically with wave height.

\begin{figure}
    \begin{center}
        \includegraphics[width=12cm]{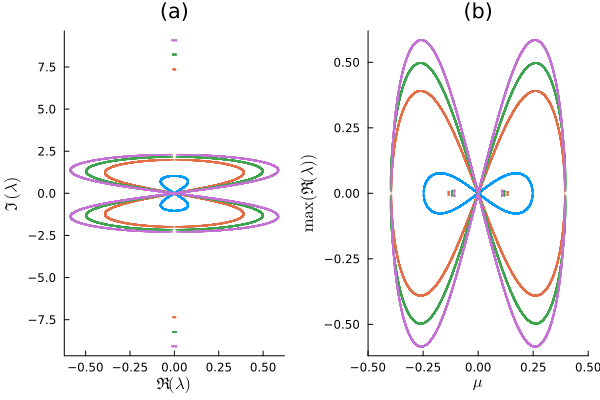}
        \caption{Plots of (a) the stability spectra and (b) the growth rates versus $\mu$ for the solutions of the classical Ostrovsky equation with $\beta=\gamma=1$ shown in Figure \ref{OstppSolnsPlot}.}
        \label{OstppStabPlot}
    \end{center}
\end{figure}

Figures \ref{OstppStabPlot}(a) and (b) include plots of the stability spectra and plots of the growth rates\footnote{Defined as the real parts of the spectrum.} versus the Floquet parameter, $\mu$, respectively, for the solutions shown in Figure \ref{OstppSolnsPlot}.  Note that in {\emph{all}} stability plots, we only plot eigenvalues that have nonzero real parts.  All four solutions are unstable with respect to the modulational instability, as is evident by the continuous curves emanating from the origin in Figure \ref{OstppStabPlot}(a).  The fact that small-amplitude $2\pi$-periodic solutions are unstable with respect to MI is consistent with the results presented in~\cite{OstrovskyMI}.  In addition, the maximum growth rates over all $\mu$ is strictly increasing as a function of the wave height.  Moreover, small-amplitude $2\pi$-periodic solutions appear to be stable  with respect to HFI.  This is consistent with the small-amplitude results presented in~\cite{OstrovskyHF}.  Interestingly, however, the three larger-amplitude solutions in Figure \ref{OstppSolnsPlot} are all unstable with respect to HFI.  This indicates that as one moves along the global bifurcation branch, there is a transition from solutions being stable to HFI to being unstable to HFI when $L=2\pi$.  The portions of the spectra corresponding to the high-frequency instabilities are the small ovals near $\Im(\lambda)=\pm 7.5$ in Figure \ref{OstppStabPlot}(a), and their associated growth rates correspond to the three small ovals inside the blue figure infinity in Figure \ref{OstppStabPlot}(b).  Finally, we were unable to find any solutions that are unstable with respect to co-periodic perturbations regardless of period or wave height.

\begin{figure}
    \begin{center}
        \includegraphics[width=12cm]{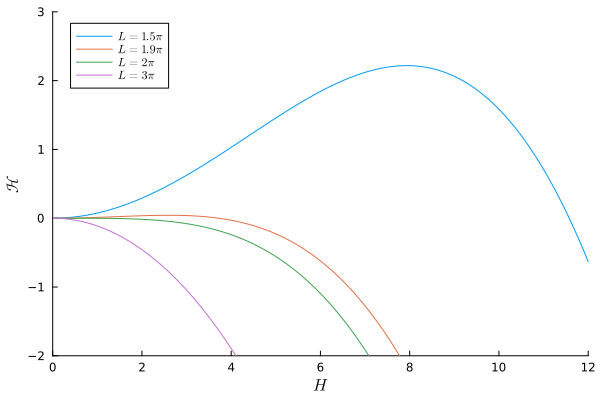}
        \caption{Plots of the Hamiltonian, $\mathcal{H}$, versus wave height, $H$, the for solutions to the classical Ostrovsky equation with $\beta=\gamma=1$ with differing periods.}
        \label{OstppHamPlot}
    \end{center}
\end{figure}

The $L^2$-norm (defined in equation (\ref{L2norm})) of  solutions in this case increases monotonically with wave height, regardless of period.  On the other hand, the monotonicity of the Hamiltonian (defined in equation (\ref{Hamiltonian})) as a function of wave height depends on the underlying period.  Figure \ref{OstppHamPlot} contains plots of the Hamiltonian versus wave height for solutions with four different periods.  Along global bifurcation branches associated with periods $L<2\pi$, the Hamiltonian initially increases, achieves a global maximum, and then decreases.  Along global bifurcation branches with $L\ge2\pi$, the Hamiltonian appears to be monotonically decreasing.  In comparison, we recall from  Remark \ref{R:monotone} that both the   $L^2$-norm and Hamiltonian of the classical KdV equation \eqref{KdV} increase monotonically as wave height increases, irrespective of the period of the underlying waves.  Additionally, when $L<2\pi$ the presence of a turning point in the Hamiltonian does not seem to trigger a co-periodic spectral instability.  This is a striking difference compared to the non-rotational Whitham and Euler equations (see Remark \ref{R:monotone}), where the presence of turning points in the Hamiltonian is associated with co-periodic instabilities.

\subsubsection{Ostrovsky Case with $-\beta=\gamma=1$}

\begin{figure}
    \begin{center}
        \includegraphics[width=12cm]{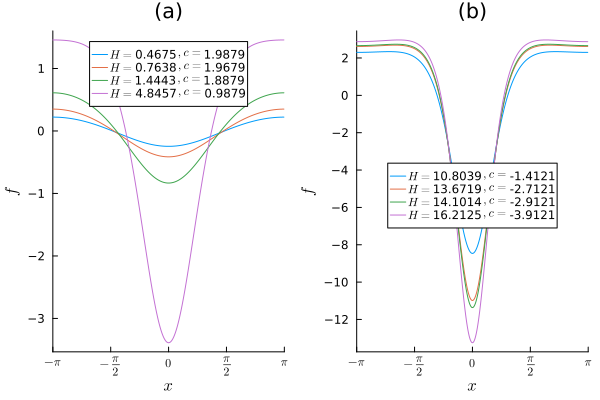}
        \caption{Plots of traveling-wave solutions to the classical Ostrovsky equation with $-\beta=\gamma=1$ and $L=2\pi$ when (a) solutions are monotonic on the half interval and (b) solutions are nonmonotonic on the half interval.}
        \label{OstmpSolnsPlot-s20}
    \end{center}
\end{figure}

When $L<2\sqrt{2}~\pi$, small- and medium-amplitude solutions are monotonic on the half period $[-\frac{L}{2},0]$.  However, once the wave height becomes large enough, the solutions become nonmonotonic on the half period.  Figure \ref{OstmpSolnsPlot-s20} includes plots of traveling-wave solutions to the classical Ostrovsky equation with $-\beta=\gamma=1$ with $L=2\pi$ when (a) solutions are monotonic on the half period and (b) solutions are nonmonotonic on the period interval.  Consistent with the results from Section \ref{Sec:Cont} there does not appear to be a solution of maximal wave height and all solutions appear to be smooth.  Further, when $L<2\sqrt{2}~\pi$, the $L^2$-norm increases monotonically with wave height while the Hamiltonian decreases to a global minimum and then increases as a function of wave height\footnote{When the solutions are nonmonotonic, we define wave height to be the difference between the global maximum and the global minimum of the solution.}.

\begin{figure}
    \begin{center}
        \includegraphics[width=12cm]{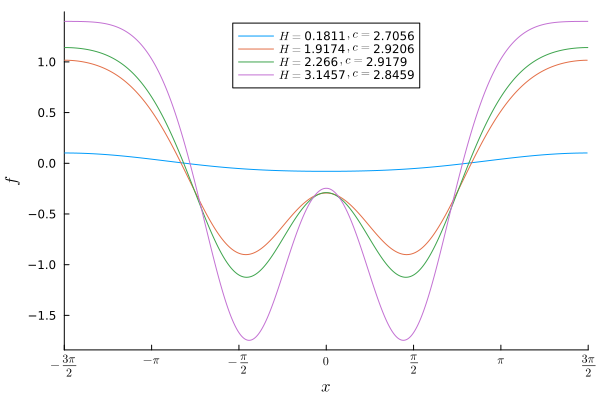}
        \caption{Plots of traveling-wave solutions to the classical Ostrovsky equation with $-\beta=\gamma=1$ and $L=3\pi$.}
        \label{OstmpSolnsPlot-s30}
    \end{center}
\end{figure}

Figure \ref{OstmpSolnsPlot-s30} includes plots of traveling-wave solutions to the classical Ostrovsky equation with $-\beta=\gamma=1$ with $L=3\pi$.  All solutions, except those with very small wave heights, are nonmonotonic on the half period.  Consistent with the results from Section \ref{Sec:Cont}, there does not appear to be a solution of maximal wave height and all solutions appear to be smooth.  The speed of the solution does not change monotonically with wave height.  The $L^2$-norm increases monotonically and the Hamiltonian decreases monotonically as functions of wave height. 

\begin{figure}
    \begin{center}
        \includegraphics[width=12cm]{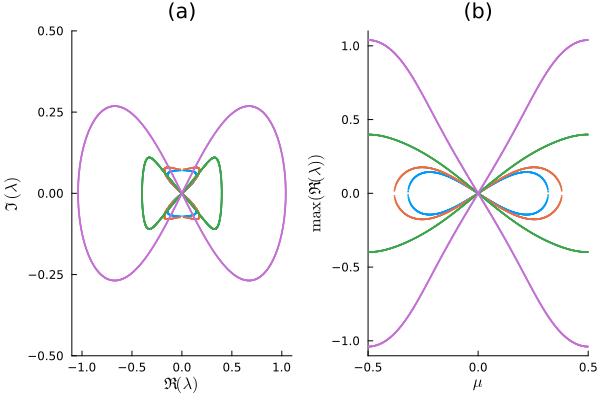}
        \caption{Plots of (a) the stability spectra and (b) the growth rates versus $\mu$ for the $2\pi$-periodic solutions of the classical Ostrovsky equation with $-\beta=\gamma=1$ shown in Figure \ref{OstmpSolnsPlot-s20}(a).}
        \label{OstmpStabPlot10}
    \end{center}
\end{figure}

Figure \ref{OstmpStabPlot10} shows the stability results for the solutions shown in Figure \ref{OstmpSolnsPlot-s20}(a).  The spectrum corresponding to the solution with the smallest wave height includes a figure eight centered at the origin.  This means that small-amplitude solutions with $L=2\pi$ are unstable with respect to MI.  This is consistent with the results in~\cite{OstrovskyMI}.  We were unable to find any HFI for small-amplitude solutions with $L=2\pi$.  This is consistent with the results in~\cite{OstrovskyHF}.  As the wave height increases, the maximal instability growth rate increases monotonically.  We were unable to find any solutions with $L=2\pi$ that are unstable with respect to co-periodic perturbations.  We note that small-amplitude solutions with $L=\pi$ are unstable with respect to HFI (plots omitted for conciseness).  This is consistent with the results in~\cite{OstrovskyHF}.  In the zero-amplitude limit when $L=\pi$, the growth rates corresponding to the HFI are larger than those corresponding to the MI.   

\begin{figure}
    \begin{center}
        \includegraphics[width=12cm]{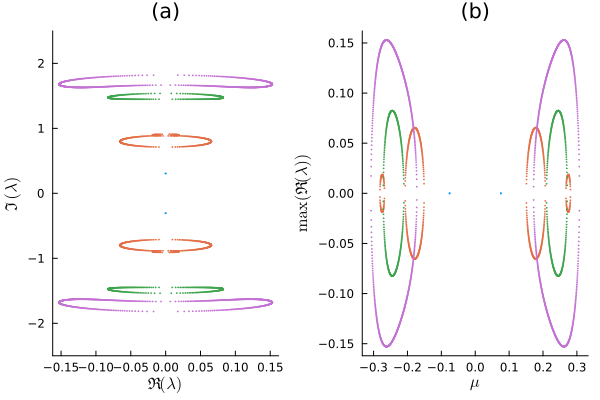}
        \caption{Plots of (a) the stability spectra and (b) the growth rates versus $\mu$ for the $3\pi$-periodic solutions of the classical Ostrovsky equation with $-\beta=\gamma=1$ shown in Figure \ref{OstmpSolnsPlot-s30}.}
        \label{OstmpStabPlot30}
    \end{center}
\end{figure}

Figure \ref{OstmpStabPlot30} shows the stability results for the $3\pi$-periodic solutions shown in Figure \ref{OstmpSolnsPlot-s30}.  Small-amplitude solutions are stable with respect to MI, but are unstable with respect to HFI.  These results are consistent with those in~\cite{OstrovskyMI} and extend those in~\cite{OstrovskyHF}.  As wave height increases, the maximal growth rate also increases.  We were unable to find any solutions with $L=3\pi$ that are unstable with respect to MI, nor were we able to find solutions with $L=3\pi$ that are unstable with respect to co-periodic perturbations.

\subsection{ILW-Ostrovsky Equation}

We now turn our attention to the ILW-Ostrovsky equation, corresponding to \eqref{OEqn} with $m(k)=k\coth(k)$.  As we will see, the results for the ILW-Ostrovsky equation are similar to those for the classical Ostrovsky equation.

\subsubsection{ILW-Ostrovsky with $\beta=\gamma=1$}

\begin{figure}
    \begin{center}
        \includegraphics[width=12cm]{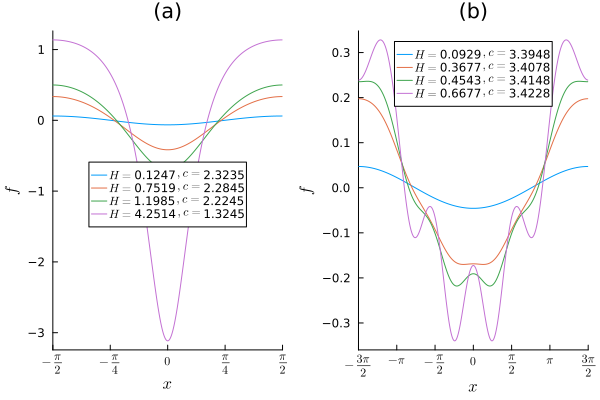}
        \caption{Plots of traveling-wave solutions to the ILW-Ostrovsky equation with $\beta=\gamma=1$ and (a) $L=\pi$ and (b) $L=3\pi$.}
        \label{ILWppSolnsPlot}
    \end{center}
\end{figure}

Figure \ref{ILWppSolnsPlot} includes plots of traveling-wave solutions of the ILW-Ostrovsky equation with $\beta=\gamma=1$ when (a) $L=\pi$ and (b) $L=3\pi$.  When $L<6.31$, small- and medium-amplitude solutions are monotonic on the half-period $[-\frac{L}{2},0]$.  However, once the amplitude becomes large enough, the solutions become nonmonotonic on that interval.  This behavior is qualitatively similar to that shown in Figure \ref{OstmpSolnsPlot-s20} for the classical Ostrovsky equation with $-\beta=\gamma=1$.  Consistent with the results from Section \ref{Sec:Cont}, there do not appear to be solutions of maximal wave height and all solutions appear to be smooth.  The $L^2$-norm and Hamiltonian both increase monotonically with wave height.  

When $L>6.31$, on the other hand, small-amplitude solutions are monotonic on the half-period $[-\frac{L}{2},0]$, but medium- and large-amplitude solutions are nonmonotonic.  This behavior is qualitatively similar to that shown in Figure \ref{OstmpSolnsPlot-s30} for the classical Ostrovsky equation with $-\beta=\gamma=1$.  There does not appear to be a solution with maximal wave height and all solutions appear to be smooth.  The $L^2$-norm increases monotonically, while the Hamiltonian decreases to a global minimum and then increases as functions of wave height.

\begin{figure}
    \begin{center}
        \includegraphics[width=12cm]{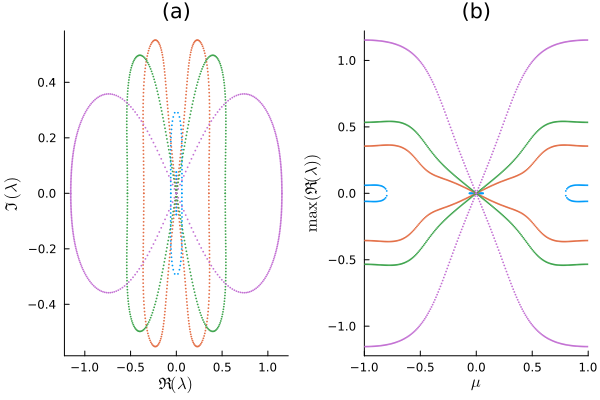}
        \caption{Plots of (a) the stability spectra and (b) the growth rates versus $\mu$ for the $\pi$-periodic solutions of the ILW-Ostrovsky equation with $\beta=\gamma=1$ shown in Figure \ref{ILWppSolnsPlot}(a).}
        \label{ILWppStabPlot10}
    \end{center}
\end{figure}

Figure \ref{ILWppStabPlot10} shows the stability results for the solutions shown in Figure \ref{ILWppSolnsPlot}(a).  The spectra (not included) for very-small-amplitude solutions with $L=\pi$ all contain small figure eights centered at the origin showing that such solutions are unstable with respect to the MI.  This is consistent with the results in~\cite{OstrovskyMI}.  The spectra for very-small-amplitude solutions also contain ovals centered on the imaginary axis away from the origin.  The ovals show that the solutions are unstable with respect to HFI-like instabilities.  In the zero-amplitude limit, the growth rate of the HFI is greater than that of the MI.  For the solution with the smallest wave height, Figure \ref{ILWppStabPlot10}(b) shows the MI as a figure infinity centered at the origin and the HFI as half ovals centered at $\mu=\pm1$.  The HFI instabilities are different than the HFI encountered in the classical Ostrovsky case because they are centered around $\mu=\pm1$ which corresponds to perturbations that have twice the period of the underlying $L=\pi$ solution.  As the wave height increases, the maximal instability growth rate increases monotonically.  Finally, we were unable to find any solutions that are unstable with respect to co-periodic perturbations.  

\begin{figure}
    \begin{center}
        \includegraphics[width=12cm]{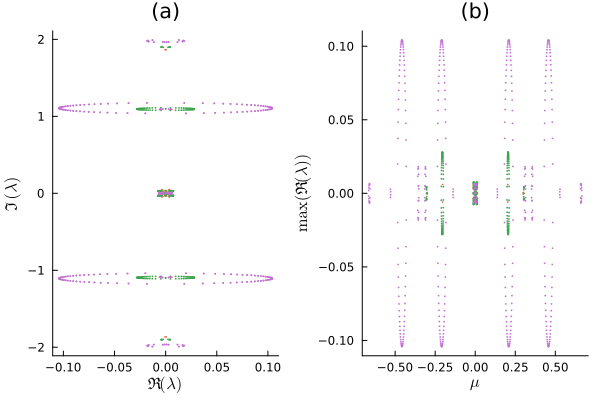}
        \caption{Plots of (a) the stability spectra and (b) the growth rates versus $\mu$ for the $3\pi$-periodic solutions of the ILW-Ostrovsky equation with $\beta=\gamma=1$ shown in Figure \ref{ILWppSolnsPlot}(b).}
        \label{ILWppStabPlot30}
    \end{center}
\end{figure}

Figure \ref{ILWppStabPlot30} shows the stability results for the solutions of the ILW-Ostrovsky equation with $\beta=\gamma=1$ and $L=3\pi$ shown in Figure \ref{ILWppSolnsPlot}(b).  Small-amplitude solutions with $L=3\pi$, including the solution with the smallest wave height, appear to be stable.  This is consistent with the results in~\cite{OstrovskyMI}.  As the wave height increases, the solutions become unstable with respect to both MI and HFI.  As the wave height increases, the maximal instability growth rate also increases.  We were unable to find any solutions that are unstable with respect to co-periodic perturbations.

\subsubsection{ILW-Ostrovsky with $-\beta=\gamma=1$}

\begin{figure}
    \begin{center}
        \includegraphics[width=12cm]{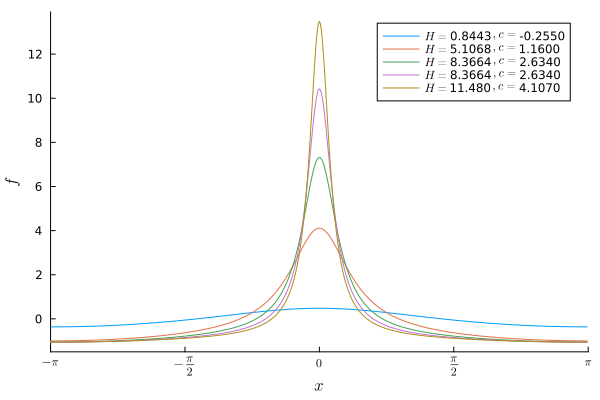}
        \caption{Plots of $2\pi$-periodic traveling-wave solutions to the ILW-Ostrovsky equation with $-\beta=\gamma=1$.}
        \label{ILWmpSolnsPlot}
    \end{center}
\end{figure}

Figure \ref{ILWmpSolnsPlot} contains plots of five $2\pi$-periodic solutions to the ILW-Ostrovsky equation with $-\beta=\gamma=1$.  Solutions with other periods are qualitatively similar, though the peak becomes more localized as the period increases.  Again consistent with Section \ref{Sec:Cont} there does not appear to be a solution with maximal wave height for solutions with any period and all solutions appear to be smooth.  The $L^2$-norm increases monotonically with wave height.  If $L>7.03$ (approximately) then the Hamiltonian decreases monotonically as wave height increases.  However, if $L<7.03$ (approximately) then the Hamiltonian increases to a global maximum and then decreases.

\begin{figure}
    \begin{center}
        \includegraphics[width=12cm]{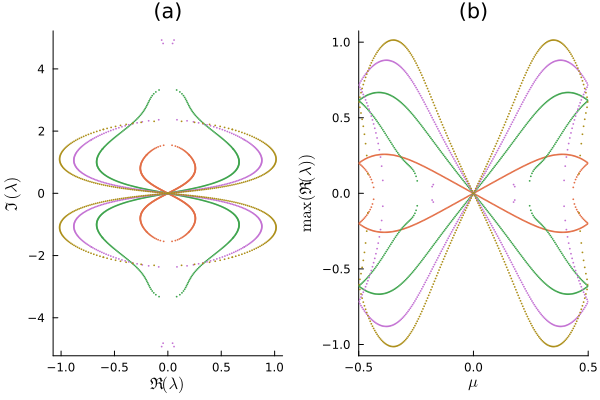}
        \caption{Plots of (a) the stability spectra and (b) the growth rates versus $\mu$ for the $2\pi$-periodic solutions of the ILW-Ostrovsky equation with $-\beta=\gamma=1$ shown in Figure \ref{ILWmpSolnsPlot}.}
        \label{ILWmpStabPlot}
    \end{center}
\end{figure}

Figure \ref{ILWmpStabPlot} shows the stability results for the solutions shown in Figure \ref{ILWmpSolnsPlot}.  Small-amplitude solutions, including the solution with smallest wave height in Figure \ref{ILWmpSolnsPlot}, are stable.  This is consistent with the results in \cite{OstrovskyMI}.  As wave height increases, the solutions become unstable with respect to MI.  Once the wave height becomes sufficiently large, the solutions are unstable with respect to both the MI and HFI.  The maximal growth rate increases with wave height.  We were unable to find any solutions that are unstable with respect to co-periodic perturbations.

\subsection{Whitham-Ostrovsky Equation}

We now turn our attention to the Whitham-Ostrovsky equation, corresponding to \eqref{OEqn} with $m(k)=\sqrt{\tanh(k)/k}$.  As described in the introduction, the classical (non-rotational) Whitham equation \eqref{e:Whitham_WW} combines the full unidirectional dispersion relation for surface water waves with a canonical shallow-water nonlinearity, and has been shown to exhibit a number of water wave phenomena outside of the long-wavelength regime including wave breaking and the famous Benjamin-Feir (modulational) instability of small-amplitude waves with large wave number.  Additionally, the local bifurcation branches for \eqref{e:Whitham_WW} (bifurcating from a constant state) are known to extend to global solution branches which terminate in a wave of highest elevation that is cusped.  Specifically, while originally conjectured by Whitham~\cite{Whithambook} it was rigorously verified by Ehrnstr\"om and Wahl\'en~\cite{Whithamcusp} that the highest wave $f_{\rm cusp}$  is smooth at all points where $f_{\rm cusp}(x)<\frac{c}{2}$, and that when $f_{\rm cusp}$ reaches the critical height $\frac{c}{2}$, then nearby one has
\begin{equation}
f_{\rm cusp}(x)\sim\frac{c}{2}-|x|^{1/2},~~~~x\rightarrow0.
\end{equation}
From our work in Section \ref{Sec:Cont}, it is reasonable to expect that these features of the global bifurcation branch persists when the Whitham equation \eqref{e:Whitham_WW} is extended to include background fluid rotation and modeled via the Whitham-Ostrovsky equation.  The numerical results below indicate this is the case, and provides evidence that global bifurcation branches for the Whitham-Ostrovsky equation terminate in a highest cusped wave.  Flamarion and Pelinovsky~\cite{WhithamOstrovsky} examines the stability of periodic and solitary solutions to the Whitham-Ostrovsky equation when $\beta=\gamma=1$.  We hope that future researchers will investigate this in detail, including how the regularity of the cusped wave may (or may not) depend on the dispersion parameter $\beta$, 
the Coriolis parameter $\gamma$, as well as the period of the limiting wave.

\subsubsection{Whitham-Ostrovsky with $\beta=\gamma=1$}

\begin{figure}
    \begin{center}
        \includegraphics[width=12cm]{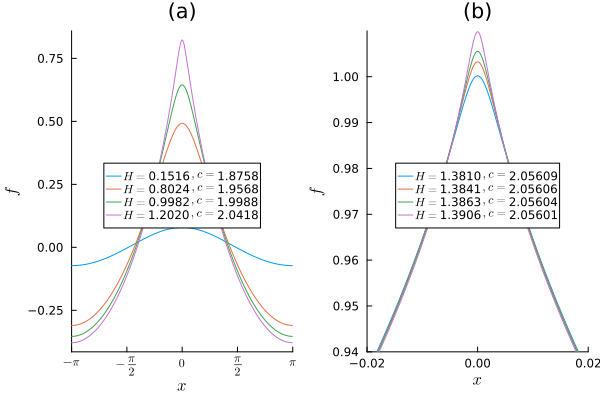}
        \caption{Plots of $2\pi$-periodic traveling-wave solutions to the Whitham-Ostrovsky equation with $\beta=\gamma=1$ and small to moderate wave height.  Figure (b) contains zooms of solutions with larger wave height near $x=0$.}
        \label{WppSolnsPlot}
    \end{center}
\end{figure}

Figure \ref{WppSolnsPlot}(a) includes plots of $2\pi$-periodic traveling-wave solutions to the Whitham-Ostrovsky equation with $\beta=\gamma=1$.  Figure \ref{WppSolnsPlot}(b) includes zoomed-in plots of $2\pi$-periodic solutions with larger wave heights.  Solutions with other periods have qualitatively similar shapes.  Consistent with the results of Section \ref{Sec:Cont}, for any choice of period there appears to be a solution of maximal wave height.  Further, the solution with maximal wave height appears to have a cusp-like shape similar to the classical Whitham equation~\cite{Whithamcusp,WhithamNearExtreme}.  As the period increases, the wave height of the solution with maximal wave height increases.  Regarding the behavior of the Hamiltonian along the global bifurcation branch, we observe that, for a given period, the Hamiltonian decreases to a local (possibly global) minimum and then increases to a local maximum.  The Hamiltonian may continue to oscillate as the wave height continues to increase similarly to what happens in the Euler and classical Whitham equations~\cite{LongFox77,LongFox78,WhithamNearExtreme}\footnote{It is computationally expensive to numerically check this statement due to the large number of Fourier modes required to accurately represent the solutions.}.  Similarly, the $L^2$-norm increases to a local maximum and then decreases to a local minimum.  This oscillatory behavior may continue as the wave height increases further.  The critical points of the Hamiltonian and $L^2$-norm occur at the same values of wave height.

\begin{figure}
    \begin{center}
        \includegraphics[width=12cm]{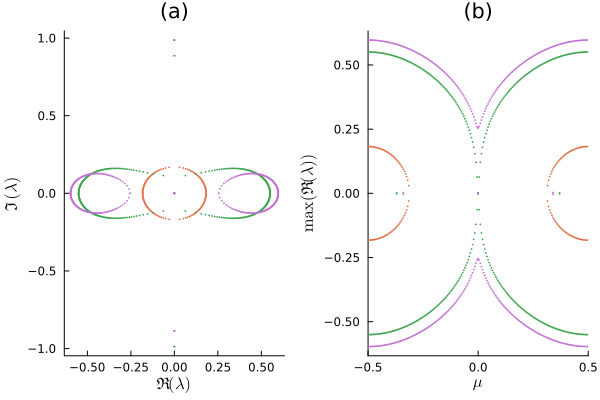}
        \caption{Plots of (a) the stability spectra and (b) the growth rates versus $\mu$ for the $2\pi$-periodic solutions of the Whitham-Ostrovsky equation with $\beta=\gamma=1$  (These stability spectra correspond to solutions with wave heights between those in Figures \ref{WppSolnsPlot}(a) and  \ref{WppSolnsPlot}(b).)}
        \label{WppStabPlot20}
    \end{center}
\end{figure}

All of the solutions in Figure \ref{WppSolnsPlot}(a) are stable.  This means that all small- and moderate-amplitude solutions of the Whitham-Ostrovsky equation with $\beta=\gamma=1$ and period $2\pi$ are stable.  The large-amplitude solutions shown in Figure \ref{WppSolnsPlot}(b) are unstable with respect to perturbations for all $\mu$ values, including $\mu=0$.  This means that solutions with large enough wave height are unstable with respect to co-periodic perturbations.  Similarly to in the classical Whitham case, the co-periodic instability ``turns on'' once the first maximum of the Hamiltonian is achieved.  The first instabilities that turn on as wave height increases away from $H=0$ when $L=2\pi$ are those with $\mu$ near 0.5.  Figure \ref{WppStabPlot20} shows how the stability spectra change as wave height changes for solutions with period $L=2\pi$ for solutions with wave heights between those in Figures \ref{WppSolnsPlot}(a) and (b).  The maximal instability growth rates increase monotonically with wave height.  

When $L=\frac{\pi}{2}$, small-amplitude solutions are unstable with respect to both the MI and the HFI.  This is consistent with the results in~\cite{OstrovskyMI,OstrovskyHF}.  Once the wave height gets large enough, solutions with period $L=\frac{\pi}{2}$ are unstable with respect to co-periodic perturbations.

\subsubsection{Whitham-Ostrovsky with $-\beta=\gamma=1$}

\begin{figure}
    \begin{center}
        \includegraphics[width=12cm]{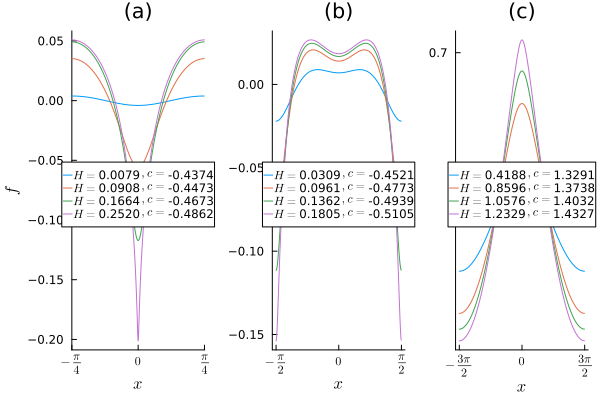}
        \caption{Plots of periodic traveling-wave solutions to the Whitham-Ostrovsky equation with $-\beta=\gamma=1$ and (a) $L=\frac{\pi}{2}$, (b) $L=\pi$, and (c) $L=3\pi$.}
        \label{WmpSolnsPlot}
    \end{center}
\end{figure}

Figure \ref{WmpSolnsPlot} includes plots of periodic traveling-wave solutions to the Whitham-Ostrovsky equation with $-\beta=\gamma=1$ and $L=\frac{\pi}{2},~\pi,$ and $3\pi$.  Solutions with period $L<2.39$, $L\in(2.39,5.82)$, and $L>5.82$ are qualitatively similar to those in Figures \ref{WmpSolnsPlot}(a), (b), and (c), respectively.  Consistent with the results of Section \ref{Sec:Cont}, there appears to be a solution of maximal wave height for all solution periods.  For solutions with period $L<5.82$, the limiting wave appears to have a narrow cusp of depression.  When $L>5.82$, the limiting wave is a wave of elevation.  When $L<5.82$ both the $L^2$-norm and the Hamiltonian, as functions of the wave height, increase to global maxima, then decrease to local minima, and then increase again.  The oscillations may continue.  The co-periodic instability is born when the maximum of the $L^2$-norm and Hamiltonian is achieved.  On the other hand, when $L>5.82$ the $L^2$-norm increases monotonically and the Hamiltonian decreases monotonically as the wave height increases.

\begin{figure}
    \begin{center}
        \includegraphics[width=12cm]{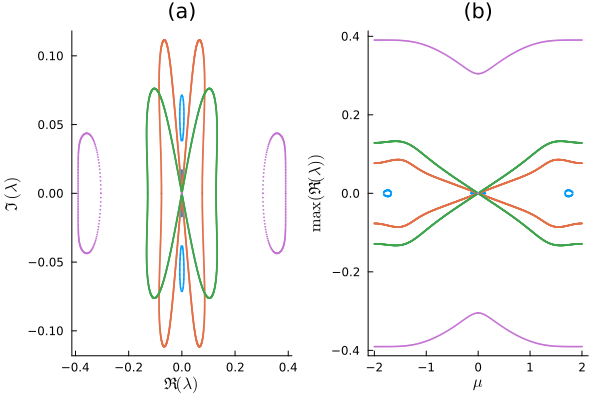}
        \caption{Plots of (a) the stability spectra and (b) the growth rates versus $\mu$ for the $\frac{\pi}{2}$-periodic solutions of the Whitham-Ostrovsky equation with $-\beta=\gamma=1$ included in Figure \ref{WmpSolnsPlot}(a).}
        \label{WmpStabPlot-s5}
    \end{center}
\end{figure}

Figure \ref{WmpStabPlot-s5} includes the stability spectra for the solutions shown in Figure \ref{WmpSolnsPlot}(a).  Consistent with the results in~\cite{OstrovskyMI}, small-amplitude solutions are unstable with respect to MI.  Additionally, small-amplitude solutions are unstable with respect to HFI.  The maximum growth rate increases monotonically with wave height.  Once the amplitude gets large enough, solutions are unstable with respect to co-periodic instabilities.

When $L\in(2.39,3.21)$, small-amplitude solutions are unstable with respect to MI.  This is consistent with the results in~\cite{OstrovskyMI}.  However, as the amplitude of the solutions increases, growth rates initially increase, but then decrease to zero.  All solutions with moderate or large wave height and $L\in(2.39,3.21)$ appear to be spectrally stable.  A similar phenomena occurs in the spatial Whitham equation~\cite{SpatialWhitham}.  When $L>3.21$, we were unable to find any instabilities whatsoever (modulational, high-frequency, or otherwise).  This shows the significant impact that the sign of $\beta$ and the addition of the rotation term can have on stability.

It is interesting from Figure \ref{WmpSolnsPlot} that the limiting highest wave with $L=\frac{\pi}{2}$ appears to have a significantly sharper crest at its peak (here occurring at the absolute minimum due to the negative wave speed) than limiting wave with $L=3\pi$.  The latter naively appears to have limiting cusped behavior similar to that found in the $\beta=\gamma=1$ case, see Figure \ref{WppSolnsPlot}.  As such, it seems possible that the regularity of the limiting highest wave may depend sensitively on $\beta$, $\gamma$, and the period of the limiting wave.  We hope future researchers investigate this observation in detail.

\section{Acknowledgements}
JDC's work was partially supported by an AMS-Simons Research Enhancement Grant for Primarily Undergraduate Institution Faculty.  The work of MAJ was partially supported by the NSF under grant DMS-2510069.

\end{document}